\documentclass[12pt]{article} 
\usepackage{tikz}
\usetikzlibrary{arrows.meta, positioning}
\usepackage{array}
\usepackage{makecell}
\usepackage{booktabs}
\usepackage{amssymb}
\usepackage{bm}
\usepackage{mathrsfs} 
\usepackage{natbib}
\usepackage{algorithm}
\usepackage{algpseudocode}
\usepackage{hyperref}
\usepackage{amsthm}
\usepackage{mathtools}
\usepackage{epstopdf,xcolor}
\usepackage{bbm}
\usepackage[colorinlistoftodos,prependcaption]{todonotes}
\usepackage{dsfont}
\usepackage{pifont}
\usepackage{subcaption}
\usepackage{tikz, subcaption}
\usetikzlibrary{bayesnet, shapes, arrows, positioning}
\usepackage{fullpage}
\usepackage{enumitem}
\usepackage{graphicx}
\usepackage[page]{appendix}
\usepackage{comment}
\usepackage{multirow}
\usepackage{authblk}
\usepackage{listings}
\usepackage{booktabs}
\usepackage{siunitx}

\allowdisplaybreaks

\newtheorem{proposition}{Proposition}
\newtheorem*{proposition*}{Proposition}

\newtheorem{example}{Example}

\newtheorem{assumption}{Assumption}

\newcommand{\pluseq}{\mathrel{+}=}
\title{\textbf{\Large Policy optimization under quantile constraints\\with an application to medical supply procurement\\for camps for forcibly displaced people}}
\author[1,3]{Dan Cunha}
\author[2,3]{Muhammad H. Zaman}
\affil[1]{Department of Mathematics and Statistics, Boston University}
\affil[2]{Department of Biomedical Engineering, Boston University}
\affil[3]{Center on Forced Displacement, Boston University}
\date{}

\begin{document}
\maketitle

\begin{abstract}
Optimizing medical supplies for camps for forcibly displaced people is a difficult task.  Orders typically need to be placed over a year in advance, accounting for 3-6 months before delivery.  The number of people arriving to and departing from camp, as well as their morbidities, are functions of stochastic systems such as conflict, climate events, and economics. Furthermore, due to constrained resources, demographic and prescription data from camps are typically collected at the population level and at monthly time intervals, making it difficult to know which people have been treated and which people have departed from camp. We provide a causal framework for combining models of displacement and morbidity drivers, along with models of camp medical operations, to address the medical-demand forecasting and optimization problems. We provide identification of the forecasted quantiles of potential untreated cases within a Markov setting. The optimization problem is then formulated as minimizing the amount of ordered medical supplies, under the constraint that the quantile of potential untreated cases is 0, under an intervention that additional medical supplies are delivered months after ordering. The additional medical supplies are treated as a shift intervention from the remaining medical supplies in camp at the time of delivery. A gradient-based methodology is developed to scale medical supply optimization for large numbers of potential morbidities. A simulation framework is provided with an example of optimizing supplies for 100 morbidities under four different conflict-displacement scenarios. In the study, we compare the quantile based constraints against current UNHCR protocols and demonstrate the importance of uncertainty control using quantile constraints.
\end{abstract}

\noindent%
\vfill

\newpage
\section{Introduction}
\label{sec:intro}
Procurement of medical supplies for refugee camps and camps for internally displaced people is difficult to do well \citep{ching2024mapping}. Camps are understaffed and have trouble keeping an inventory on their current supplies. The highly stochastic nature of climate-related and conflict-related events makes it difficult to forecast the number of people arriving to camp and their medical needs. Local epidemics are hard to predict. Aid organizations rely on donations from medical suppliers which sometimes yield nearly-expired or otherwise ill-proportioned medical supplies, and the delivery can take many months \citep{alemayehu2026challenges,unhcr2023essential}. 

\begin{figure}[t]
    \centering
    \includegraphics[width=1.\linewidth]{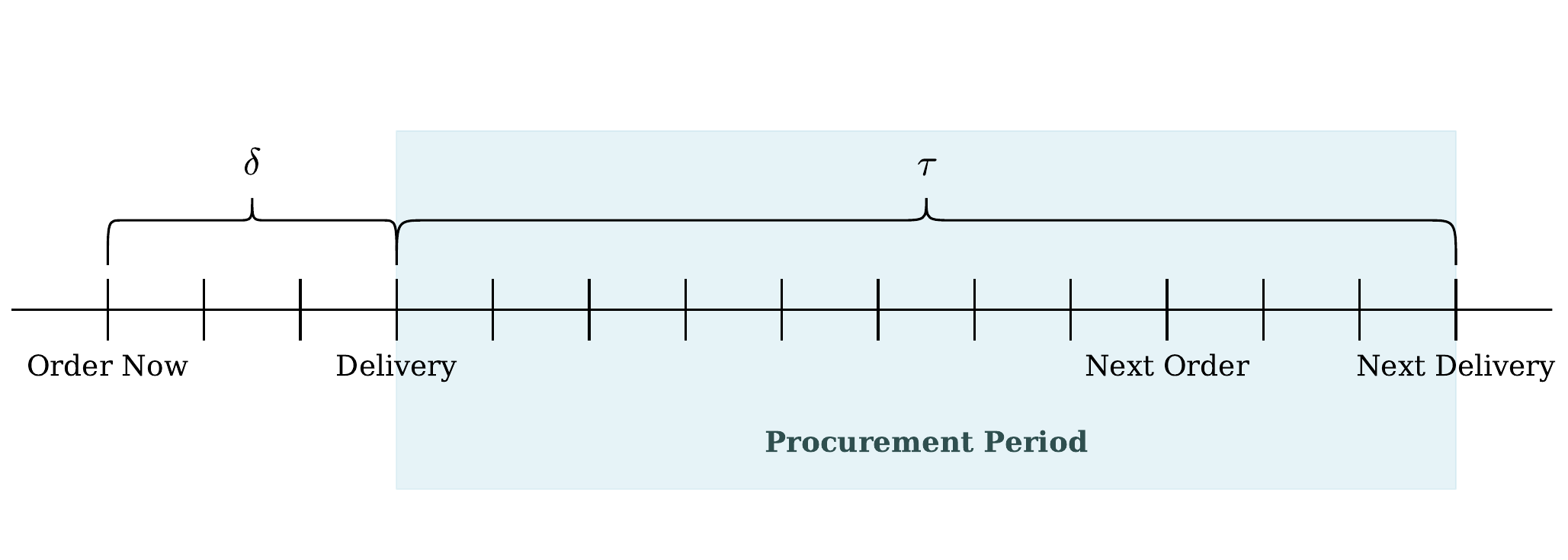}
    \caption{\textbf{What are the minimum medical supplies to order, such that the potential $\xi$-quantile of untreated cases at the end of the procurement period is $0$, in a setting of fluctuating camp populations and morbidities due to economic, conflict, and climate events?}
    }
    \label{fig:procurement}
\end{figure}

Please see Figure \ref{fig:procurement} for an example of the procurement process under consideration. Let $\mathbf{\color{blue}{s}}$ be a vector of supplies being ordered for each morbidity at month $t$. The order is then  delivered $\delta$ months later, increasing the remaining medical supplies $S_{t+\delta} += \mathbf{\color{blue}{s}}$, where $+=$ means $S_{t+\delta}$ is increased by $\mathbf{\color{blue}{s}}$. The supplies are intended to last for $\tau$ months, which we call the procurement period. We wish to order the minimum number of medical supplies according to a cost function, while constraining the potential $\xi$-quantile of the untreated cases at the end of the procurement period, having intervened on the supplies at month $\delta$, i.e. $U^{(S_{t+\delta}+=\mathbf{\color{blue}{s}})}_{t+\delta+\tau}$, given the current state of the system $L_t$. Concretely,  

\begin{equation*}
\begin{aligned}
    \hat{\mathbf{\color{blue}{s}}} = \arg\min_{\mathbf{\color{blue}{s}}} \quad & c(\mathbf{\color{blue}{s}};\boldsymbol{\phi}) \\
    \text{subject to} \quad & q_{\xi,j}=0, \text{ for }j = 1,\dots, n_0,
\end{aligned}
\end{equation*}
where $q_{\xi,j}\equiv F_{U^{(S_{t+\delta}+=\mathbf{\color{blue}{s}})}_{t+\delta+\tau,j}|L_t}^{-1}(\xi)$ is the marginal quantile of potential untreated cases for the $j$th morbidity under the medical supply intervention, and $c$ is a cost function of the medical supplies, such as $c(\mathbf{\color{blue}{s}};\boldsymbol{\phi}) = \boldsymbol{\phi}'\mathbf{\color{blue}{s}}$ or $c(\mathbf{\color{blue}{s}};\boldsymbol{\phi}) = \|\boldsymbol{\phi} \odot \mathbf{\color{blue}{s}}\|_2^2$. The cost parameters $\boldsymbol{\phi}$ are fixed and can represent the price of each medical supply type, for example. Compared to a constraint on the expectation of the untreated cases, placing a quantile constraint allows users more control over the optimization process. For example, if $\xi = 0.95$, then the potential $0.95$-quantile of the untreated cases under medical supply intervention is constrained to be $0$.

There are many other confounding considerations to handle. The camp population is changing due to displacement drivers, and the morbidity distributions are changing due to the nature of displacement as well as climate and environmental factors. Furthermore, morbidity distributions of infectious diseases will depend on adequately available medical supplies, or will otherwise spread at higher rates. We assume statistical models are available for the occurrence of displacement drivers, morbidity drivers, as well as morbidity incidence rates.  We also assume statistical models are available for predicting displacement and particularly how many people arrive to camp as a result. For situations where camps collect data at a population level and monthly temporal granularity, it is not possible to know which of the treated/untreated people have left or stayed at camp each month, and we provide a set of conservative assumptions to handle this challenge. Each of these models is used within a larger graphical model framework for understanding how displacement and morbidity dynamics lead to camp population and medical utilization dynamics.

\subsection{How are medical supply orders currently made by UNHCR?}
\label{sub:UNHCR_alg}
\cite{unhcr2023essential} provides a protocol for how camps should order medical supplies. Their approach uses the previous year's data to project medical utilization in the following year.  First, they require the camp to calculate the total consumption of each medicine in the reference year, by logging their initial stock, plus any deliveries they received, and subtract the closing stock from the end of the year. They then divide this number by the number of months in the review period, adjusting for the amount of time the drug was out of stock. This gives the average monthly consumption. They then adjust this number by multiplying an ``average utility'' variable, which can be used to account for change in the camp's population.  They use this updated monthly consumption to compute the amount of drug needed for the entire procurement period, plus a three month lead time for delivery. Please see Figure \ref{fig:procurement} for a visualization. Finally, they add safety stock at a recommended 20 percent of the total order, to account for unforeseen changes in population, morbidity distribution, medical supply expiration, or delivery disruption.

\subsection{Contributions}
We make the following contributions in this work. First we characterize the data, which are assumed to be monthly-granularity and population-level data. Modeling data such as these introduces certain challenges, namely, that it is not possible to know which of the untreated cases stayed in camp and which have left. We provide a set of assumptions sufficient for handling this challenge. We then provide a graphical model for capturing the dynamics of displacement, morbidity incidence, treatment assignment, and medical supply inventories, and review the literature for available models for each of the conditional distributions in our graphical model. 

As our optimization criterion requires constraining quantiles of a potential untreated population count, we employ a causal inference framework. Specifically, we provide identification for quantiles of the potential untreated distribution at the end of the procurement period, having applied a \textit{shift} intervention \citep{haneuse2013estimation}, that is, a medical supply delivery that shifts the currently available medical stock at the time of delivery, which is three months from the time of ordering.

We make a number of methodological contributions as well. As untreated cases are bounded below by zero, they cause problems for na\"{\i}vely implemented optimization. We provide a reparameterization result for optimizing under constraints on untreated cases that may be of interest to the broader implementation science community. To enable gradient-based optimization within a stochastic integral approach, we provide a set of approximations sufficient for taking advantage of the reparameterization trick within stochastic Monte Carlo integrals, which is commonly used in the optimization of variational autoencoders \citep{kingma2013auto}. Finally, we provide a comprehensive simulation study covering four conflict and displacement scenarios and comparing multiple quantile constraints against the UNHCR protocol for ordering medical supplies.

\subsection{Related work}
Our work is related to operations research, contributions in reinforcement learning, and statistics literature. The UNHCR has provided guidelines on ordering medical supplies for camps for displaced people \citep{unhcr2023essential}. \cite{wang2018quantile} developed an estimation framework for identifying quantile-optimal treatment regimes in precision medicine. In the reinforcement learning setting, \cite{jung2022quantile} impose quantile constraints on the problem of optimizing Markov decision processes. \cite{jiang2022quantile} optimize a quantile objective directly. \cite{levi2008approximation} address multi-period stochastic inventory control problem constrained by periodic order limits and fixed lead times. \cite{li2018inventory} model hospital inventory for expiring pharmaceutical drugs constrained by fixed demand and stochastic lead times. \cite{tan2024optimization} employ a metaheuristic Multi-Objective Grey Wolf Optimizer (MOGWO) to simultaneously optimize profit and required storage space limits under stochastic demand. \cite{spiegelman2026optimizing} explored optimizing complex intervention packages through adaptive trial designs. In the next section, we provide a literature review for models of conflict, climate, and morbidities, which are assumed in this paper.

\subsection{Paper organization}
The paper is organized as follows.  In Section \ref{sec:model}, we introduce each of the dynamic variables in our model and provide a directed acyclic graph (DAG) representation of our conditional independence assumptions. We provide a brief review of some of the conditional models assumed in the DAG. In Section \ref{sec:inference}, we characterize the procurement objective within a potential outcomes framework.  By applying a shift intervention at the time of delivery, and propagating the effect of that intervention through our dynamic network, we can evaluate the potential $\xi$-quantile of remaining untreated cases by the end of the procurement period. In Section \ref{sec:methodology}, we provide details on estimation and provide an optimization algorithm. Finally, in Section \ref{sec:simulations}, we provide four simulation conflict and displacement scenarios for optimizing medical supply for 100 different morbidities.
\section{Model}
\label{sec:model}

\subsection{Model variables}
We consider a single camp setting, where there are $n_1$-upstream locations from which displaced people may be arriving. We assume data are available at a monthly temporal resolution and at camp population resolution.  Let $P_t$ be the number of people registered in camp at the end of month $t$. The number of people registered in camp at time $t$ can be decomposed as the number of people from month $t-1$, plus those who arrived $A_t$, minus those who exited $E_t$,
\[
P_t = P_{t-1} + A_t - E_t,
\]
and the number of people arriving may be decomposed over the locations they are arriving from,
\[
A_t = A_{t,1} + A_{t,2} + \cdots + A_{t,n_1}.
\]
This decomposition is necessary as displacement models typically condition on a single source location. Suppose there are $n_2$ categories of potential displacement drivers at these source locations, such as economics, conflict, drought, flood, food insecurity, loss of cattle, etc. Define $D_t$ with dimension $(n_1+1)\times n_2$ as the intensity/occurrence of each of these displacement drivers at each of the upstream locations as well as the camp location,
\[
D_{t} = 
\begin{array}{cl}
  \begin{matrix}
    \text{economics} & \text{conflict} & \text{drought} & \dots & \text{flood}
  \end{matrix} & \\

  \underbrace{
    \begin{bmatrix}
      \hphantom{\text{economics}} & \hphantom{\text{conflict}} & \hphantom{\text{drought}} & \hphantom{\dots} & \hphantom{\text{flood}} \\
      & & & & \\
      & & & & \\
      & & & &
    \end{bmatrix}
  }_{\text{\normalsize $n_2$ displacement drivers}}
  &
  \hspace{-1.2em}
  \left\} \vphantom{\begin{bmatrix} \\ \\ \\ \\ \end{bmatrix}} \right.
  \text{$n_1+1$ locations}
\end{array}.
\]

Displaced people may develop morbidities due to these drivers during displacement as well as while they reside at camp. They may also be exposed to other drivers of morbidities, which we assume are included in the columns of $D_t$. For example, we may include climate dynamics related to the onset of malaria or prolonged heat exposure in $D_t$. Let $M_t$ be a vector of length $n_0$ representing the count of each morbidity present in the camp at the end of month $t$.

\subsubsection{Modeling treatment supply and prescriptions}
Let $S_t$ also be a vector length $n_0$ representing the count of available treatments for each of the respective $n_0$ morbidities. In order to maintain simplicity in our presentation, we assume a one-to-one relationship between treatments and their corresponding morbidities, but this is not necessary for our general framework and can be extended to include a many-to-many mapping between treatments and morbidities. We further assume treatment for each morbidity includes all of the required medications needed to treat the morbidity in full. This assumption may also not be necessary, if morbidities can be defined in stages, with different medications and dosages depending on the levels.  Finally, as camp data are collected at the population level, we assume the prescription for a morbidity is the same for everyone. But once again, this assumption may not be necessary in our framework if the camp data also include monthly demographic population data; then treatment medications and dosages could be adjusted for each demographic, and the corresponding population medical supply utilization could take the demographic distribution into account.

Let $T_t$ also be an $n_0$-length vector of the count of each morbidity that was treated. We assume every morbidity present during month $t$ is treated if there are available treatments,
\[
T_t = \text{min}(M_t, S_t),
\]
where the $\text{min}$ operation is vectorized for each $n_0$ morbidities. If there are not enough treatment supplies for morbidity $i$, then the $\text{min}$ operation evaluates to what remains in $S_{t,i}$. The treatment supplies for the following month are then updated accordingly,
\[
S_{t+1} = S_t - T_t.
\]
Depending on available camp data, it may also be possible to include expiration as part of the medical supply depletion.

\subsubsection{Modeling untreated cases at the population level}
Denote the number of untreated morbidity cases as,
\[
U_t = M_t - T_t,
\]
which is an $n_0$-length vector of counts of untreated cases for each morbidity. Due to the resolution of the camp data, we do not know which of the untreated people in camp stay in camp versus leave camp, therefore, we assume conservatively that all untreated cases stay in camp. Since we also assume the camp does not receive any interim medical deliveries, once the treatment supplies for a morbidity are depleted, all cases of that morbidity, for the remainder of the procurement period, are left untreated.
\begin{example}
    Suppose there are 10000 people in camp and the supply of malaria pills becomes depleted at time $t$. Suppose there are $U_{t} = 2000$ untreated cases that month. The following month, the camp population reduces to $P_{t+1} = 9000$, with $A_{t+1} = 1000$ new people arriving to camp and $E_{t+1} = 2000$ exiting camp. We assume, at time $t+1$, only $P_{t+1} - U_t = 7000$ people have not yet been diagnosed with malaria. Out of those $7000$, say $M^* = 1400$ new cases of malaria are developed and $M_{t+1} = U_{t+1} = U_t + M_{t+1}^* = 3400$ total cases are assumed.
\end{example}
The morbidities at the following time point, $M_{t+1} = U_t + M^*_{t+1}$, are the number of untreated cases from the previous time point plus any additional cases $M^*_{t+1}$ from the population $P_{t+1} - U_t$.

\subsection{Model dependencies and conditional distributions}
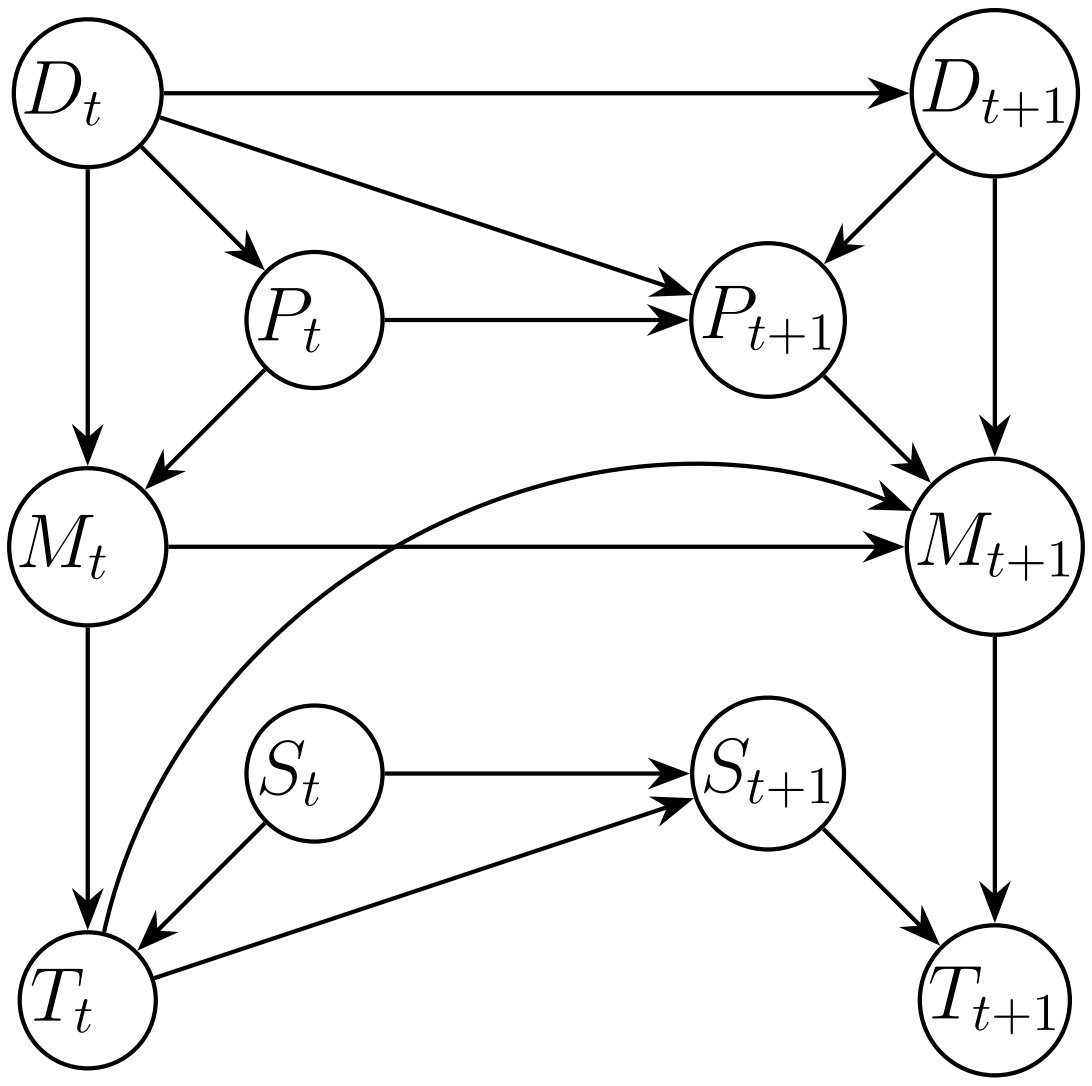
\begin{figure}[t]
    \centering
    \begin{tikzpicture}[
        >={Stealth[scale=1.2]}, % Modern arrowheads
        every node/.style={circle, draw, minimum size=9mm, inner sep=0pt, font=\sffamily\large},
        thick
        ]

        % ==========================
        % Time 1 Variables
        % ==========================
        \node (E1) at (0, 4.5) {$D_{t\ \ }$};
        \node (P1) at (1.5, 3.0) {$P_{t\ \ }$};
        \node (M1) at (0, 1.5) {$M_{t\ \ }$};
        \node (T1) at (0, -1.5) {$T_{t\ \ }$};
        \node (S1) at (1.5, 0.0) {$S_{t\ \ }$};
        
        % ==========================
        % Time 2 Variables
        % ==========================
        \node (E2) at (6, 4.5) {$D_{t+1}$};
        \node (P2) at (4.5, 3.0) {$P_{t+1}$};
        \node (M2) at (6, 1.5) {$M_{t+1}$};
        \node (T2) at (6, -1.5) {$T_{t+1}$};
        \node (S2) at (4.5, 0.0) {$S_{t+1}$};

        % ==========================
        % Cross-time edges
        % ==========================
        
        \draw[->] (E1) -- (E2);
        \draw[->] (S1) -- (S2);
        \draw[->] (P1) -- (P2);
        \draw[->] (E1) -- (P2);
        \draw[->] (T1) -- (S2);
        \draw[->] (M1) -- (M2);
        %\draw[->] (T1) -- (M2);
        \draw[->, bend left=50] (T1) to (M2); 
        
        % ==========================
        % Within Time 1 edges
        % ==========================
        \draw[->] (E1) -- (P1);
        \draw[->] (E1) -- (M1);
        \draw[->] (S1) -- (T1);
        \draw[->] (P1) -- (M1);
        \draw[->] (M1) -- (T1);
        %\draw[->, bend right=35] (P1) to (T1); 

        % ==========================
        % Within Time 2 edges
        % ==========================
        \draw[->] (E2) -- (P2);
        \draw[->] (E2) -- (M2);
        \draw[->] (S2) -- (T2);
        \draw[->] (P2) -- (M2);
        \draw[->] (M2) -- (T2);
        %\draw[->, bend left=35] (P2) to (T2); 

    \end{tikzpicture}
    \caption{A graphical model of two time points. The displacement and morbidity drivers $D_t$ evolve via a Markov chain and emit population count $P_t$ and their corresponding morbidities $M_t$. The number of treated individuals $T_t$ is driven by the numbers of morbidities $M_t$ and the numbers of medical supply units $S_t$. The population count at the next time is a function of the previous count and new arrivals and departures due to past and current drivers. The morbidities at the next time point are a function of untreated individuals from the previous time point and new arrivals. The supplies at the next time point $S_{t+1} = S_t - T_t$ are the supplies at the previous time minus the number of prescribed treatments.}
    \label{fig:DAG}
\end{figure}

Throughout the remainder of the paper, we assume the conditional dependence structure from the directed acyclic graph depicted in Figure \ref{fig:DAG}. In this section, we outline our reasoning for choosing these relationships, what each conditional model represents, and the corresponding literature on each model.
\subsubsection{Models of displacement drivers}
Figure \ref{fig:DAG} has conditional distributions $D_t \to D_{t+1}$. This is a set of models of how the displacement and morbidity drivers evolve over time. For example, there are models of when and where conflicts occur/persist, as well as climate events such as drought, flooding, hurricanes, etc. These models may be extended to depend on longer histories such as $D_{t-1},D_{t-2},\dots$ without any major changes to our causal inference framework. Note there may be dependence within these models, as drought at time $t$ may drive conflict at time $t+1$.

Predicting conflict events is notoriously hard and models should be region specific, as conflicts are heterogeneous in nature \citep{cederman2017predicting}. \cite{ward2013learning} provide models for country specific conflict prediction at a monthly time resolution and up to a 6 month lead time. For predicting conflict within Nigeria, \cite{dorff2020networks} use network data to model armed-group-specific conflict data and provide predictions on a yearly temporal resolution. \cite{rod2025predicting} uses protest data to predict armed conflict at continental scale in Africa using a monthly temporal resolution and $0.5$ degree spatial resolution. They report forecasts with lead times up to $36$ months in advance. \cite{randahl2025forecasting} use machine learning models to forecast electoral violence world wide with a 2-year lead time. 

There are many kinds of climate events that drive displacement in different ways. Acute climate events such as flood and hurricanes can cause surges of displacement due to their rapid onset. Flood events are typically very hard to predict and have lead times on the scale of hours \citep{mosavi2018flood}. Modern machine learning approaches for predicting rain fall with 12-18 hour lead times report higher accuracy than climatology forecasts \citep{kalita2026data}. Hurricanes are typically forecasted with lead times in the hourly range \citep{boussioux2022hurricane}. Chronic climate events develop across a relatively longer time scale and last for longer periods of time. Recent models of drought can have lead times on the order of a few months \citep{dikshit2021drought}. Models of food insecurity due to both drought, conflict, and socioeconomic factors are being worked on as well \citep{liu2025foodinsecurity}.

\subsubsection{Models of population displacement and camp arrivals}
Please note the conditional distribution of the number of people in camp $(P_t, D_t, D_{t+1}) \to P_{t+1}$ in Figure \ref{fig:DAG}. The count can be decomposed using the number of people arriving to camp, $A_{t+1}$, and the number of people exiting from camp, $E_{t+1}$, as $P_{t+1} = P_{t} + A_{t+1} - E_{t+1}$. Both $A_{t+1}$ and $E_{t+1}$ are modeled conditioned on information about displacement drivers, $(D_{t},D_{t+1})$, such as conflict and drought.

Regarding camp arrivals, models of population displacement are becoming more available as various sources of data are being utilized. Earlier models use agent based modeling for simulating decisions of people displaced from their homes \citep{groen2016simulating,suleimenova2017generalized}. \cite{xue2025using} extend the agent based simulation framework by forecasting conflict locally, assuming conflict affects migration within 0.1 degree radius from where the conflict occurred. They further combine various sources of data for their simulation framework including information on ethnolinguistic groups, GDP per capita, population density, governance quality, and conflict history. To better simulate the displacement trajectories of people, they use location graphs for information about potential routes, their distances, and available camps. \cite{henningsen2025big} enumerates the various sources of data available for modeling people's displacement trajectories, \cite{henningsen2025early} focuses on acute events that drive mass displacement and develops an early warning system, and \cite{wells2025gridding} use models to disaggregate migration statistics to achieve higher resolution on the spatial distribution of displacement. High resolution satellite imagery is currently being used to better understand the extent of damages due to conflict \citep{sticher2026advancing}, which in turn can be used to better understand the number of people displaced from their homes. The Danish Refugee Council has created the Anticipatory Humanitarian Action for Displacement (AHEAD) model, which uses a Bayesian dynamic linear model for modeling displacement within state/regional levels as well as district/county levels of countries and across borders in a set of countries \citep{kjaerum_ahead_model}. 

There is little coverage of camp departures in the literature, and there are only a few camp-specific statistics reported.  For example, the average length of stay at the Moria camp in Greece 2018 was 71 nights \citep{van2021mental}. Whereas, long-term statistics on exile duration are reported at 10.3 years on average, with a median duration of 4 years \citep{devictor2017many}. If camps logged numbers of arrivals/departures over time, these could be used to build the model in question, however due to the crisis nature of these camps, such statistics have been reported as difficult to maintain \citep{alemayehu2025availability}. These data sources seem to be less available in the literature, but are fundamental in the proposed framework for modeling medical needs over time.

\subsubsection{Models of morbidity distribution in forcibly displaced populations}
The conditional model $(M_t, T_t, D_{t+1},P_{t+1}) \to M_{t+1}$ in Figure \ref{fig:DAG} represents models of the count of each morbidity within the camp at time $t+1$, as a function of displacement and morbidity drivers $D_{t+1}$, the population size $P_{t+1}$, and the number of untreated cases from the previous time . There are many morbidities that could be included in the $M_t$ vector, and we do not cover them all here. 

The World Health Organization (WHO) provides research on the burden of infectious disease by location as it relates to climate trends \citep{who_climate_predict_infectious}. The literature on the onset of infectious disease breakouts, epidemics, and pandemics is vast. However, infection rates and disease burden are context specific and studies specific to displaced populations should be prioritized.  For example, tuberculosis has been reported twice as likely in a displaced population compared to a country's general population \citep{kimbrough2012burden}. However, due to the crisis nature of displacement events, measuring infection rates in displaced populations is generally very difficult \citep{reed2017forced}.

Despite the difficulties of modeling infectious disease in displaced populations, some progress can still be made by utilizing models for general populations.  An important example is malaria. In an internally displaced people's camp in Ethiopia, malaria pills were reported as particularly unavailable in camp medical supplies compared to demand \citep{alemayehu2025availability}. Significant progress on forecasting malaria outbreaks has been made in the literature.  \cite{teklehaimanot2004weather} report forecasting capabilities using observed weather data of 9-12 weeks in cold districts of Ethiopia and 6-10 weeks in hot districts. \cite{thomson2006malaria} show malaria models based on current weather in Botswana have a lead time of 1 month, but by incorporating weather forecasting as well, achieve reasonably accurate forecasts for malaria 4-5 months lead time.
\section{Inference}
\label{sec:inference}
Let $U_{t+\delta+\tau}^{(S_{t+\delta}+=\mathbf{\color{blue}{s}})}$ be the potential untreated cases at the end of the procurement period (i.e. time $t+\delta+\tau$), having intervened on the medical supplies $S_{t+\delta}$ at the time of delivery $t+\delta$, increasing the medical supplies by $\mathbf{\color{blue}{s}}$ units. That is, we define the shift intervention \citep{haneuse2013estimation,sani2020identification}, using the notation $+=$, to be the intervention that increases the medical supplies $S_{t+\delta}$ by $\mathbf{\color{blue}{s}}$. We wish to minimize a cost function of supplies being ordered while maintaining that a specified $\xi$-quantile of the potential untreated distribution is 0, conditioned on current information at time $t$,

\begin{equation}
\label{eq:opt_criterion}
\begin{aligned}
    \hat{\mathbf{\color{blue}{s}}} = \arg\min_{\mathbf{\color{blue}{s}}} \quad & c(\mathbf{\color{blue}{s}};\boldsymbol{\phi}) \\
    \text{subject to} \quad & q_{\xi,j}=0, \text{ for }j = 1,\dots, n_0,
\end{aligned}
\end{equation}
where $L_t = (D_t,P_t,M_t,S_t,T_t)$ and $q_{\xi,j}\equiv F_{U^{(S_{t+\delta}+=\mathbf{\color{blue}{s}})}_{t+\delta+\tau,j}|L_t}^{-1}(\xi)$ is the marginal $\xi$-quantile for the $j$th morbidity,
\[
F_{U^{(S_{t+\delta}\pluseq\mathbf{\color{blue}{s}})}_{t+\delta+\tau,j} \mid L_t}^{-1}(\xi) \equiv \inf \left\{ u \ge 0 : F_{U^{(S_{t+\delta}\pluseq\mathbf{\color{blue}{s}})}_{t+\delta+\tau,j} \mid L_t}(u) \ge \xi \right\}\text{, for }1\le j \le n_0.
\]

In order to identify our causal estimand, we make the following assumptions. As stated in Section \ref{sec:model}, we assume no untreated cases leave camp and any untreated morbidity remains untreated until the end of the procurement period. Both of these assumptions are commensurate with current UNHCR protocols \citep{unhcr2023essential}. We assume the conditional independences and Markov property from the directed acyclic graph in Figure \ref{fig:DAG} hold as well, which imply the usual consistency and no unobserved confounding assumptions needed for our identification proof \citep{pearl2009causality}. The Markov assumption is needed to forecast forward in time, since none of the reviewed models have forecasting lead times up to 15 months.

We also need to account for positivity of the morbidity distribution under the shift intervention. When large medical order deliveries are made, the positivity assumption may be needed, for example, so that the distribution of morbidities has positive density when conditioned on a small number of untreated cases from the previous month. Whereas, when medical supplies are depleted, the positivity assumption may be needed such that the distribution of morbidities has positive density when accounting for a large number of untreated cases from the previous month. This latter point may be especially important when considering infectious diseases.

\begin{assumption}[Positivity]
\label{assm:positivity}
For any candidate medical supply order $\mathbf{\color{blue}{s}}$ and each month $k$ during the procurement period, any combination of the conditioning variables $(M_k, T_k, D_{k+1}, P_{k+1})$ for the morbidity distribution of $M_{k+1}$ that can occur under the shift intervention $S_{t+\delta} \pluseq \mathbf{\color{blue}{s}}$ has positive density in the observational distribution.
\end{assumption}

Under these assumptions, we identify our causal estimand using an approach similar to the longitudinal g-formula \citep{robins1986new}, adjusted to handle shift interventions \citep{haneuse2013estimation,sani2020identification}, extended to handle quantiles of potential outcomes. The proof is in the appendix.
\begin{proposition}[Quantile identification under shift intervention on medical supplies]
\label{prop:identifiability}
Let $S_{t+\delta}\pluseq \mathbf{\color{blue}{s}}$ denote the shift intervention of delivering additional medical supplies at time $t+\delta$. Under the structural causal model in Figure \ref{fig:DAG} and positivity in Assumption \ref{assm:positivity}, the $\xi$-quantile vector $\boldsymbol{F}_{U^{(S_{t+\delta}+=\mathbf{\color{blue}{s}})}_{t+\delta+\tau}|L_t}^{-1}(\xi)$ of potential untreated cases, conditioned on the current covariates $L_t$, is nonparametrically identified.
\end{proposition}

\section{Methodology}
\label{sec:methodology}
In this section, we discuss our assumptions for how estimation is done for each of the conditional distributions represented in Figure \ref{fig:DAG} and provide a methodology for estimating our identified causal estimand from Proposition \ref{prop:identifiability}. Following that, we provide a procedure for optimizing medical supply orders under the constraint that the potential $\xi$-quantile of untreated cases is constrained to 0.
\subsection{Estimation}
\label{sec:estimation}
The estimation of our causal estimand follows in two main steps. The first step regards estimation of the conditional distributions in our graph from Figure \ref{fig:DAG}, and the second step develops methodology needed to estimate the quantile of potential untreated cases.  

First, we assume each of the conditional distributions in our graph from Figure \ref{fig:DAG} are parametrically modeled and estimated by maximizing their likelihood distributions. Each of the integrals within the longitudinal g-formula in our causal estimand are estimated using Monte Carlo averaging of samples from the estimated conditional distributions. Note, we use samples from the estimated conditional distributions, since we have not observed data from the empirical distribution after time $t$; we utilize the Markov assumption from Figure \ref{fig:DAG} to forecast forward in time.

Suppose $N$ Monte Carlo samples, $1\le i \le N$, are simulated from the conditional distributions according to the graphical structure in Figure \ref{fig:DAG}, starting with time $t+1$ conditioned on the current observations $L_t = (D_t, P_t, M_t, S_t, T_t)$, to time $t+\delta$ when the sample $S_{t+\delta}$ is shifted according to the medical supply delivery $\mathbf{\color{blue}{s}}$, and from there until the end of the procurement period at time $t+\delta+\tau$. Once we reach time $t+\delta+\tau$, we can estimate the potential CDF for each $j$th morbidity,
\begin{equation}
\label{eq:morbid_monte_carlo_est}
    \hat{F}_{M^{(S_{t+\delta}+=\mathbf{\color{blue}{s}})}_{t+\delta+\tau,j}|L_t}(u) = \frac{1}{N} \sum_{i = 1}^N \hat{F}_{M_{t+\delta+\tau,j}|H_{t+\delta+\tau,(i)}}(u)
\end{equation}
where $H_t = (D_t, P_t, M_{t-1}, T_{t-1})$ is the set of conditioning variables for $M_t$ according to Figure \ref{fig:DAG}. Note, we use the subscript $(i)$ to denote the $i$th Monte Carlo sample and the subscript $j$, without parentheses, to denote the $j$th component of the corresponding vector.

Regarding estimation of the quantile of potential untreated cases $\boldsymbol{F}_{U^{(S_{t+\delta}+=\mathbf{\color{blue}{s}})}_{t+\delta+\tau}|L_t}^{-1}(\xi)$, we take the following steps. Recall that untreated cases are the difference of number of morbidities minus number of treated cases, $U_t = M_t - T_t$, and the number of treated cases is assumed to be the minimum of the number of morbidity cases and available medical supplies, $T_t = \min(M_t, S_t)$. Putting these together,
\begin{align*}
    U_t &= M_t - \min(M_t, S_t)\\
    &= \max(0, M_t - S_t)\\
    &= \max(0, G_t),
\end{align*}
where we define the \textit{gap} random variable $G_{t} \equiv M_t - S_t$ for all time points. As the DAG has been simulated up until time $t+\delta+\tau$, the supplies variable $S_{t+\delta+\tau,(i)} = S_{t+\delta+\tau-1,(i)} - T_{t+\delta+\tau-1,(i)}$ is fixed, and therefore $G_{t+\delta+\tau}$ and $U_{t+\delta+\tau}$ are only random in $M_{t+\delta+\tau}$. If we can estimate the quantile of potential gaps $G_{t+\delta+\tau}$, then by the equivariance property of quantiles, the quantile of potential untreated cases $U_{t+\delta+\tau}$ is obtained by applying $f(\cdot) = \max(0,\cdot)$ to the quantile of potential gaps $G_{t+\delta+\tau}$. To that end, note by definition of $G$,
\[
\hat{F}_{G_{t+\delta+\tau,j}|H_{t+\delta+\tau,(i)}}(u) = \hat{F}_{M_{t+\delta+\tau,j}|H_{t+\delta+\tau,(i)}}(u + S_{t+\delta+\tau,(i),j}),
\]
which, by extending Equation \ref{eq:morbid_monte_carlo_est}, yields the corresponding potential CDF,
\[
\hat{F}_{G^{(S_{t+\delta}+=\mathbf{\color{blue}{s}})}_{t+\delta+\tau,j}|L_t}(u) = \frac{1}{N} \sum_{i = 1}^N \hat{F}_{G_{t+\delta+\tau,j}|H_{t+\delta+\tau,(i)}}(u).
\]
The $\xi$-quantile of this estimated potential CDF can be numerically computed using an infimum bisection method. Thus, by equivariance, our causal estimand can be estimated for each $j$th morbidity as,
\begin{equation}
\label{eq:untreated_to_gap}
    \hat{F}_{U^{(S_{t+\delta}+=\mathbf{\color{blue}{s}})}_{t+\delta+\tau,j}|L_t}^{-1}(\xi) = \max\left(0, \hat{F}_{G^{(S_{t+\delta}+=\mathbf{\color{blue}{s}})}_{t+\delta+\tau,j}|L_t}^{-1}(\xi)\right).
\end{equation}

\subsection{Reparameterizing the optimization problem}
There is a challenge that occurs with the equality constraints in the optimization problem in Equation \ref{eq:opt_criterion}. First of all, due to the $\max(0,\cdot)$ function, the gradient may not be defined at $q_{\xi,j} = 0$. Secondly, if the gradient $\nabla_{\mathbf{\color{blue}{s}}} q_{\xi,j}$ was defined at $q_{\xi,j} = 0$, the gradient itself would also be $\nabla_{\mathbf{\color{blue}{s}}} q_{\xi,j} = 0$, since the quantiles are bounded below by 0. In this case, for any set of Lagrange multipliers $\lambda_j$ for $j = 1,\dots,n_0$, and any feasible point $\mathbf{\color{blue}{s}}^* \in \mathbb{R}_+^{n_0}$ that satisfies the equality constraint in Equation \ref{eq:opt_criterion}, we have,
\begin{align*}
\nabla_{\mathbf{\color{blue}{s}}} c(\mathbf{\color{blue}{s}}^*,\boldsymbol{\phi}) &= -\sum_{j = 1}^{n_0} \lambda_j \nabla_{\mathbf{\color{blue}{s}}} q_{\xi,j}\\
&= -\sum_{j = 1}^{n_0} \lambda_j \cdot \mathbf{0}\\
&= \mathbf{0},
\end{align*}
where $q_{\xi,j}$ implicitly depends on the feasible point $\mathbf{\color{blue}{s}}^*$. This result cannot be true for any of the cost functions we consider in this paper, and since the result is for all feasible points, the \textit{Karush-Kuhn-Tucker} (KKT) necessity condition is violated. As a consequence, constraint qualification cannot hold by the KKT theorem \citep{vandenberghe2004convex}.

However, from Equation \ref{eq:untreated_to_gap}, we have a way of representing quantile constraints on potential untreated cases in terms of the potential gap random  variables instead. The following two sets of optimization constraints are equivalent due to their equivariance; setting the $\xi$-quantile of untreated cases to equal $0$ is equivalent to setting the $\xi$-\textit{gap}-quantiles to $\leq 0$,
\begin{equation}
\label{eq:opt_constraints}
\begin{aligned}
q_{\xi,j}=0, \text{ for }j = 1,\dots, n_0 \iff r_{\xi,j}\leq 0, \text{ for }j = 1,\dots, n_0,
\end{aligned}
\end{equation}
where $r_{\xi,j}\equiv \hat{F}_{G^{(S_{t+\delta}+=\mathbf{\color{blue}{s}})}_{t+\delta+\tau,j}|L_t}^{-1}(\xi)$ are the \textit{gap}-quantiles. These \textit{gap}-quantiles are not bounded below by zero and thus do not cause the problem demonstrated above. The Lagrangian for Equation \ref{eq:opt_criterion} can be written in terms of $\xi$-gap-quantiles as,
\begin{equation}
\label{eq:opt_criterion2}
\begin{aligned}
     \mathcal{L}(\mathbf{\color{blue}{s}},\boldsymbol{\lambda}) = c(\mathbf{\color{blue}{s}};\boldsymbol{\phi}) + \sum_{j  = 1}^{n_0} \lambda_j r_{\xi,j}\text{, for }\lambda_j\geq 0,
\end{aligned}
\end{equation}
and solved using a primal-dual algorithm. Specifically, as the number of constraints $n_0$ can be quite large (we take $n_0=100$ in our simulation study, and camps can be responsible for ordering up to $5000$ different medicines), we aim to employ a gradient-descent-ascent algorithm. In the next section, we introduce a few assumptions needed to take advantage of gradient-based optimization.

\subsection{Optimization}
\label{sec:optimizing}
We now wish to optimize the medical supplies being ordered at time $t$, which will be delivered at time $t+\delta$, and which will need to be just enough supplies to treat all morbidities until the end of the procurement period $t+\delta+\tau$. As the number of different morbidities $n_0$ can be large, we derive an additional set of modeling assumptions to enable gradient-based optimization.  Furthermore, as the optimization occurs within a stochastic system, we take advantage of reparameterizations so that gradients can be computed within Monte Carlo approximations \citep{kingma2013auto}.  To that end, we make the following assumptions,

\begin{assumption}
\label{assm:reparameterization}
    For each time $t$, the conditional distribution of morbidities $M_{t} \mid H_{t}$ belongs to a location-scale family compatible with the reparameterization trick,
    \[
    M_{t} = \boldsymbol{f}(H_{t}, \boldsymbol{\epsilon}_{t}),
    \]
    where $\boldsymbol{\epsilon}_{t}$ is a random noise vector independent of $H_t$, and $\boldsymbol{f}$ is continuously differentiable with respect to $M_{t-1}$ and $T_{t-1}$. Furthermore, the conditional marginal CDFs of $M_{t} \mid H_{t}$ are continuously differentiable with respect to their arguments and $(M_{t-1}, T_{t-1})$, with strictly positive marginal densities on their support.
\end{assumption}
The location-scale part of Assumption \ref{assm:reparameterization} is needed to ensure we can take gradients within stochastic integrals of the estimated quantile of potential untreated cases, and the requirements for continuously differentiable CDF and strictly positive density are required so that the gradient is well-defined, which will be made more clear momentarily. 

Recall from Section \ref{sec:model} that the total morbidities decompose as $M_t = U_{t-1} + M^*_t$, where $U_{t-1} = M_{t-1} - T_{t-1}$ represents untreated cases carried over from the previous month and $M^*_t$ denotes new cases. Because $U_{t-1}$ is deterministic and differentiable with respect to $M_{t-1}$ and $T_{t-1}$, it acts as a location shift on $M_t$. Thus, the conditions in Assumption \ref{assm:reparameterization} also apply to the conditional distribution of new cases $M^*_t \mid H_t$. Finally, we place a differentiable approximation on the number of treated individuals,
\begin{assumption}
\label{assm:treatment_approx}
    We approximate the number of treated cases $T_{t} = \text{min}(S_{t},M_{t})$ using a differentiable function \citep{nesterov2005smooth},
    \[
    T_{t} \approx S_{t} - \frac{1}{\rho}\log\left(1 + \exp{(\rho(S_{t} - M_{t}))}\right),
    \]
    for a suitably large value $\rho$.
\end{assumption}

The intervention on supply $S_{t+\delta}\pluseq \mathbf{\color{blue}{s}}$ only travels stochastically through the treated population $T_{t+\delta}$, the numbers of morbidities at the next time step $M_{t+\delta+1}$, and the amount of supplies at the next time step $S_{t+\delta+1} = S_{t+\delta} - T_{t+\delta}$, before the Markov process repeats. Assumption \ref{assm:reparameterization} is needed so that the noise variables $\boldsymbol{\epsilon}_{t}$ do not depend on the intervention, and as such, the gradients of Monte Carlo averages can be evaluated. Assumption \ref{assm:treatment_approx} is needed so the gradient can flow through $T_t$ as well.

\subsubsection{Estimating the gradient}
The estimated potential \textit{gap}-quantile vector $\boldsymbol{r}_{\xi} \equiv \hat{\boldsymbol{F}}_{G^{(S_{t+\delta}+=\mathbf{\color{blue}{s}})}_{t+\delta+\tau}|L_t}^{-1}(\xi)$ can be evaluated using numerical methods as described in Section \ref{sec:estimation}. However, taking its gradient requires more attention.

While each potential marginal CDF $\hat{F}_{G^{(S_{t+\delta}+=\mathbf{\color{blue}{s}})}_{t+\delta+\tau,j}|L_t}(u)$ is a Monte Carlo average of known CDF functions $\hat{F}_{M_{t+\delta+\tau,j} | H_{t+\delta+\tau,(i)}}(u+S_{t+\delta+\tau,(i),j})$, the inverse of this average is generally not analytically tractable. However, the analytic form for the gradient of the inverse can be evaluated using an implicit function approach,
\begin{equation}
\label{eq:implicit_function}
\begin{aligned}
 \nabla_{\mathbf{\color{blue}{s}}} \hat{F}_{G^{(S_{t+\delta}+=\mathbf{\color{blue}{s}})}_{t+\delta+\tau,j}|L_t}^{-1}(\xi) 
 &= -\frac{\left.\nabla_{\mathbf{\color{blue}{s}}} \hat{F}_{G^{(S_{t+\delta}+=\mathbf{\color{blue}{s}})}_{t+\delta+\tau,j}|L_t}(u)\right\vert_{u = r_{\xi,j}}}{\left.\hat{f}_{G^{(S_{t+\delta}+=\mathbf{\color{blue}{s}})}_{t+\delta+\tau,j}|L_t}(u)\right\vert_{u = r_{\xi,j}}}\\
 &= -\frac{\left.\sum_{i=1}^N \nabla_{\mathbf{\color{blue}{s}}} \hat{F}_{M_{t+\delta+\tau,j} \mid H_{t+\delta+\tau,(i)}}(u+S_{t+\delta+\tau,(i),j})\right\vert_{u = r_{\xi,j}}}{\left.\sum_{i=1}^N \hat{f}_{M_{t+\delta+\tau,j} \mid H_{t+\delta+\tau,(i)}}(u+S_{t+\delta+\tau,(i),j})\right\vert_{u = r_{\xi,j}}},
\end{aligned}
\end{equation}
where $r_{\xi,j} \equiv \hat{F}_{G^{(S_{t+\delta}+=\mathbf{\color{blue}{s}})}_{t+\delta+\tau,j}|L_t}^{-1}(\xi)$ is evaluated using the numerical bisection discussed in Section \ref{sec:estimation}. By Assumption \ref{assm:reparameterization}, the numerator is continuously differentiable through $S_{t+\delta+\tau,(i),j}$ and the morbidity conditioning history $H_{t+\delta+\tau}$, specifically through $T_{t+\delta+\tau-1,(i)}$ and $M_{t+\delta+\tau-1,(i)}$. The gradient can go inside the sum due to the reparameterization part of Assumption \ref{assm:reparameterization}, since the stochastic part of the Monte Carlo integrals is independent of the intervention. Furthermore, the denominator is strictly positive, as it is a sum of strictly positive densities. 

We put these results into Algorithm \ref{alg:nonstat_val} for minimizing medical supplies while controlling the potential distribution of untreated cases using quantile constraints.
\begin{algorithm}
\caption{Policy optimization with quantile constraints}
\label{alg:nonstat_val}
\begin{algorithmic}[1]
\State \textbf{Input:} Current state $L_t$, estimated conditional distributions from Figure \ref{fig:DAG}, initial supply order vector, initial multipliers $\boldsymbol{\lambda}\geq\mathbf{0}$, quantile level $\xi$, sample size $N$, smooth-min parameter $\rho$, learning rates $(\eta_s,\eta_{\lambda})$
\State \textbf{Output:} Optimized medical supply intervention $\hat{\mathbf{\color{blue}{s}}}$
\State Set $\mathbf{\color{blue}{s}}$ to initial supply order vector
\While{not converged}
    \State \textbf{Step 1: Forward simulate trajectories and estimate $\mathbf{r}_{\xi}(\mathbf{\color{blue}{s}})$}
    \For{$i = 1, \dots, N$}
        \State Initialize trajectory $i$ at time $t$ with $L_t$
        \For{$k = t+1, \dots, t+\delta+\tau-1$}
            \State Sample $D_{k,(i)}, P_{k,(i)}$ and noise $\boldsymbol{\epsilon}_{k,(i)}$
            \State Compute $M_{k,(i)} = \boldsymbol{f}(H_{k,(i)}, \boldsymbol{\epsilon}_{k,(i)})$ \Comment{Assumption \ref{assm:reparameterization}}
            \State Compute $S_{k,(i)} = S_{k-1,(i)} - T_{k-1,(i)} + \mathbb{I}(k = t+\delta)\mathbf{\color{blue}{s}}$
            \State Compute $T_{k,(i)}$ via smooth-min of $(S_{k,(i)}, M_{k,(i)})$ with $\rho$ \Comment{Assumption \ref{assm:treatment_approx}}
        \EndFor
        \State Sample $D_{t+\delta+\tau,(i)}, P_{t+\delta+\tau,(i)}$ to form $H_{t+\delta+\tau,(i)}$ and set $S_{t+\delta+\tau,(i)} = S_{t+\delta+\tau-1,(i)} - T_{t+\delta+\tau-1,(i)}$
    \EndFor
    \For{$j = 1, \dots, n_0$}
        \State Compute $r_{\xi,j} \equiv \hat{F}_{G^{(S_{t+\delta}+=\mathbf{\color{blue}{s}})}_{t+\delta+\tau,j}\mid L_t}^{-1}(\xi)$ via infimum bisection (Section \ref{sec:estimation})
    \EndFor
    \State \textbf{Step 2: Implicit differentiation and parameter update}
    \For{$j = 1, \dots, n_0$}
        \State Holding $r_{\xi,j}$ fixed and reusing the cached trajectories $\{H_{t+\delta+\tau,(i)}, S_{t+\delta+\tau,(i)}\}_{i=1}^N$, evaluate $\nabla_{\mathbf{\color{blue}{s}}} r_{\xi,j}$ via Equation \ref{eq:implicit_function}
    \EndFor
    \State Compute loss gradient:
    \[
        \nabla_{\mathbf{\color{blue}{s}}} \mathcal{L}(\mathbf{\color{blue}{s}},\boldsymbol{\lambda}) = \nabla_{\mathbf{\color{blue}{s}}} c(\mathbf{\color{blue}{s}}; \boldsymbol{\phi}) + \sum_{j=1}^{n_0} \lambda_j \nabla_{\mathbf{\color{blue}{s}}} r_{\xi,j}
    \]
    \State Update $\mathbf{\color{blue}{s}} \gets \max\!\left(\mathbf{0},\, \mathbf{\color{blue}{s}} - \eta_s \nabla_{\mathbf{\color{blue}{s}}} \mathcal{L}(\mathbf{\color{blue}{s}},\boldsymbol{\lambda})\right)$
    \State Update $\boldsymbol{\lambda} \gets \max\!\left(\mathbf{0},\, \boldsymbol{\lambda} + \eta_{\lambda} \boldsymbol{r}_{\xi} \right)$
\EndWhile
\State \Return $\hat{\mathbf{\color{blue}{s}}} \gets \mathbf{\color{blue}{s}}$
\end{algorithmic}
\end{algorithm}
\section{Simulation study optimizing for 100 medicines in 4 conflict scenarios}
\label{sec:simulations}
\begin{figure}
    \includegraphics[width=1.\linewidth]{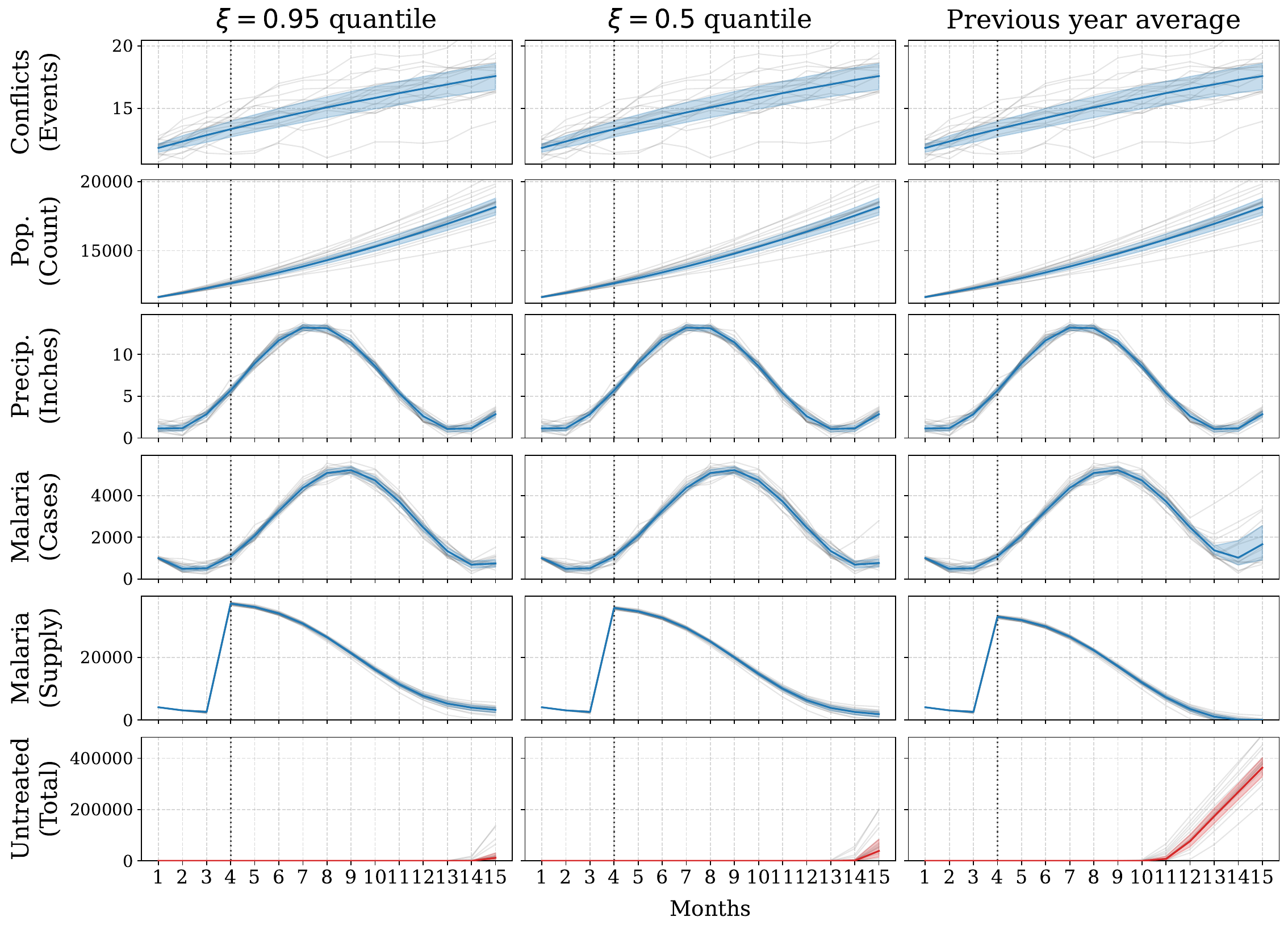}
    \caption{Ten thousand simulations from the first DGP with 100 morbidities and quadratic population dependence on the number of conflict events (see Table \ref{tab:dgp_specs}). Two quantiles from the proposed approach $(\xi \in\{0.95,0.5\})$ and the UNHCR \textit{previous average} approach are evaluated.(\textit{Left})  Policy optimization with quantile constraints $\xi = 0.95$. (\textit{Middle}) Same as Left but using quantile constraints $\xi = 0.5$. (\textit{Right}) Optimization according to the UNHCR \textit{previous average} method. The vertical dotted line is the time of delivery. The number of malaria cases is shown for all three scenarios in row 4, and the corresponding malaria drug supply is in row 5 below it. The total number of untreated cases for all 100 morbidities is in the last row.
    }
    \label{fig:simulation}
\end{figure}

\begin{figure}
    \includegraphics[width=1.\linewidth]{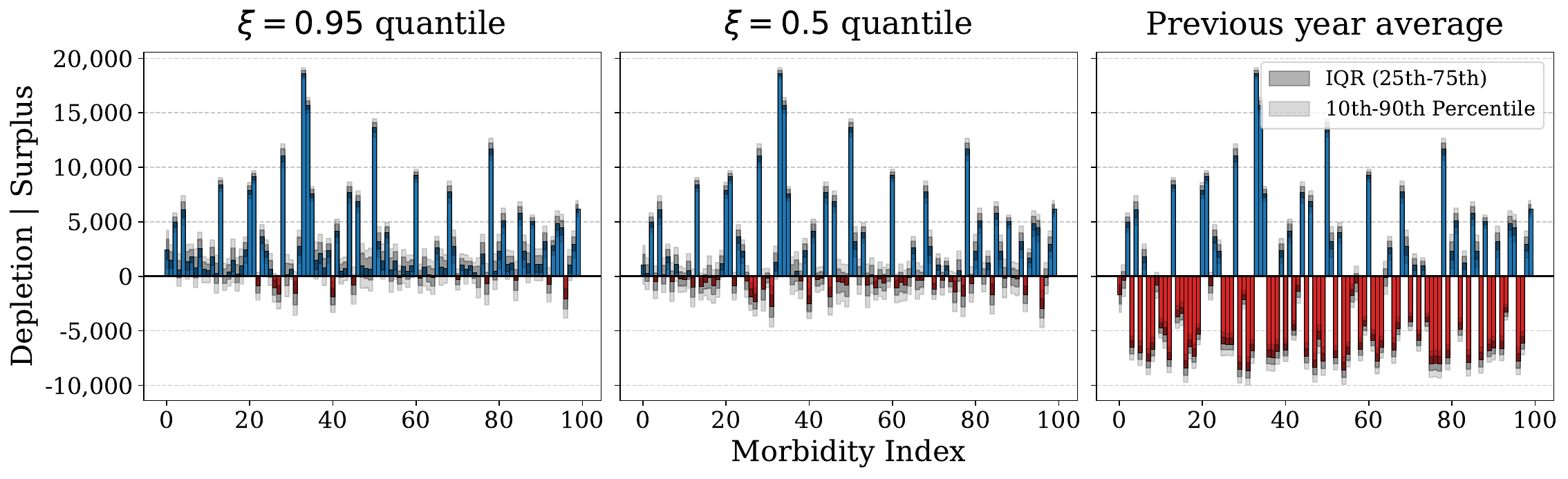}
    \caption{A corresponding figure showing the surplus/depletion of medical supplies for each of the 100 morbidities by the end of the procurement period for the three methods under consideration.}
    \label{fig:surplus_depletion}
\end{figure}

We construct four simulated data studies to compare policy optimization with quantile constraints versus with the UNHCR recommended protocols, which we call the \textit{previous average} approach. The simulated study is modeled after characteristics of the displacement scenario in the Amhara region over the last 5 years. For example, conflict from January 2020 to July 2023 ranged from 5 events to 120 events per month in the Amhara region \citep{acled2023amhara}. We assume camps accommodate tens of thousands of people in the region \citep{unocha2024ethiopia}. The region can have rainy seasons with up to 10 inches of rain per month \citep{sewagegn2025rainfall}. And risk of malaria infection has been reported to be $69\%$ of the population \citep{who2024malariaethiopia} in 2024. As malaria drug supply was notably out of stock in Amhara's internally displaced people's camps \citep{alemayehu2025availability}, we place an emphasis on malaria in our results. However, the full simulated studies include 100 different medicines that need to be procured.

There are four different data generating processes (DGPs) we use to compare the two methods. The first DGP simulates conflict as an AR1 process which starts below stationarity and increases towards stationarity throughout the study, with a camp population distribution that depends quadratically on the number of conflict events.  The second DGP has a conflict distribution that begins at stationarity, and the camp population distribution depends linearly on the number of conflict events. The third DGP has a nonstationary increasing conflict distribution and a camp population distribution that includes turnover and depends linearly on the number of conflicts. The final DGP has a de-escalation in conflict events, with a camp population distribution that has turnover and depends quadratically on the number of conflict events. Table \ref{tab:dgp_specs} provides further information about each of the four DGPs.

The conditional distributions of the DGPs from the graphical factorization in Figure \ref{fig:DAG} are specified as follows. The displacement and morbidity drivers $D_{t}$ are conflict and precipitation at the camp location. The conflict model follows an AR1 process $D_{(0),t+1} = \theta_0 + \theta_1 D_{(0),t} + \sigma_{D_{(0)}} \epsilon_{D_{(0)},t+1}$ and the precipitation model $D_{(1),t+1} = \mathrm{ReLu}\big(\alpha_0 + \alpha_1 D_{(1),t} + \alpha_2 \sin(2\pi t / 12) + \alpha_3 \cos(2\pi t / 12) + \sigma_{D_{(1)}}\epsilon_{D_{(1)},t+1}\big)$. The population model has an AR1 property as well as dependence on the number of conflicts, $P_{t+1} = \beta_0 + \beta_1 P_t + \beta_2 D_{(0),t+1} + \beta_3 D_{(0),t+1}^2 + \sigma_{P} \epsilon_{P,t+1}$. When $\beta_3>0$ in DGPs 1 and 4, the dependence is quadratic. Whereas in DGPs 2 and 3, when $\beta_3 = 0$ and $\beta_2>0$, the dependence is linear. Finally, we assume there are 100 different morbidities that occur in the camp in all four DGPs. The morbidities follow a linear incidence rate with additive Gaussian noise: $M_{t+1} = U_t + \max(0, P_{t+1}- U_t) \times (\eta_0 + \boldsymbol{\eta}_{1}' D_{t+1}) + \sigma_M \epsilon_{M, t+1}$, where $U_t$ represents the untreated cases from the previous time step, $\eta_0$ is the baseline marginal incidence, and the $\boldsymbol{\eta}_1$ coefficient vector represents linear rate adjustments from current morbidity drivers.

We evaluate two policy optimization methods in our study. The first method is policy optimization under quantile constraints as described in Algorithm \ref{alg:nonstat_val}. We assume an L2-norm cost function, with an equal weight $\phi_j = 1$ for each medical supply unit,
\begin{equation}
\label{eq:est_opt_criterion_QUANTILE}
\begin{aligned}
    c(\mathbf{\color{blue}{s}},\boldsymbol{\phi}) = \|\mathbf{\color{blue}{s}}\|_{2}^2.
\end{aligned}
\end{equation}
We apply this method for two separate quantile constraints $\xi \in \{0.95,0.5\}$. 

The second method is the procedure outlined by \cite{unhcr2023essential}, which we call the \textit{previous average} method. Please see Section \ref{sub:UNHCR_alg} for an overview of the UNHCR's guidelines for ordering medical supplies. One of the parameters is an utilization variable which is meant to capture changes in the camp population or changes in morbidity rates during the reference year. However, there are no guidelines for how to estimate this utilization variable. In our study, we assume camp managers fit a linear regression of the camp population with respect to time using the 12-month reference period. That regression is then used to extrapolate the average camp population during the procurement period. Finally, the ratio of the estimated average population during the procurement period divided by the average population during the reference period is used as the utilization multiplier. 

Data are first simulated for a full year and we assume those data are available for estimation in the two policy optimization methods. The \textit{previous average} UNHCR method uses the average medical supply usage from the initial 12 months and estimates the population growth as a linear model with a slope with respect to time. The quantile constrained model also uses the initial 12 months to fit the parameters for each of the conditional distributions in the DAG from Figure \ref{fig:DAG}. The models are assumed to have the same parametric form as those in the DGP, but the population model fits both linear and quadratic terms for the camp population dependence on conflict in all 4 scenarios. Both methods then estimate the optimal medical supply order using only the first 12 months of data. Following that, to assess how well each method works, data are then simulated under each estimated medical supply order for an additional 15 months, allowing for a $\delta = 3$ month delivery time and a $\tau = 12$ month procurement period.

Please see Figures \ref{fig:simulation} and \ref{fig:surplus_depletion} for results of the two methods applied to data from the first DGP. The figures for the other 3 DGPs are in the appendix. These figures show the results from 10000 forward simulations under each method's medical supply order. Table \ref{tab:sim_results} has the simulation results from the three approaches across the four DGPs. 

\begin{table}
\centering
\resizebox{\textwidth}{!}{%
\begin{tabular}{l l l p{6.2cm}}
\toprule
\textbf{Scenario} & \textbf{True Conflict Model} & \textbf{True Population Model} & \textbf{Description} \\
\midrule
\begin{tabular}[t]{@{}l@{}}Quadratic population\\dependence on conflict\end{tabular} &
\begin{tabular}[t]{@{}l@{}}$D_{(0),t+1} = \theta_0 + \theta_1 D_{(0),t} + \sigma_{D_{(0)}} \epsilon_{D_{(0)},t+1}$ \\ $0 < \theta_1 < 1,\; D_{(0),0} < \mu_D$\end{tabular} &
$P_{t+1} = P_t + \beta_3 D_{(0),t+1}^2 + \sigma_P \epsilon_{P,t+1}$ &
Increasing conflict with quadratic population dependence on conflict. \\
\addlinespace[0.5em]
\begin{tabular}[t]{@{}l@{}}Linear population\\dependence on conflict\end{tabular} &
\begin{tabular}[t]{@{}l@{}}$D_{(0),t+1} = \theta_0 + \theta_1 D_{(0),t} + \sigma_{D_{(0)}} \epsilon_{D_{(0)},t+1}$ \\ $0 < \theta_1 < 1,\; D_{(0),0} = \mu_D$\end{tabular} &
$P_{t+1} = P_t + \beta_2 D_{(0),t+1} + \sigma_P \epsilon_{P,t+1}$ &
Stationary conflict distribution with linear population dependence on conflict. \\
\addlinespace[0.5em]
\begin{tabular}[t]{@{}l@{}}Linear population\\dependence with turnover\end{tabular} &
\begin{tabular}[t]{@{}l@{}}$D_{(0),t+1} = \theta_0 + \theta_1 D_{(0),t} + \sigma_{D_{(0)}} \epsilon_{D_{(0)},t+1}$ \\ $\theta_1 = 1,\; \theta_0 > 0$\end{tabular} &
$P_{t+1} = \beta_0 + \beta_1 P_t + \beta_2 D_{(0),t+1} + \sigma_P \epsilon_{P,t+1}$ &
Non-stationary, linearly increasing conflict and monthly camp turnover ($0 < \beta_1 < 1$), linear population growth. \\
\addlinespace[0.5em]
\begin{tabular}[t]{@{}l@{}}Quadratic population\\dependence with de-escalation\end{tabular} &
\begin{tabular}[t]{@{}l@{}}$D_{(0),t+1} = \theta_0 + \theta_1 D_{(0),t} + \sigma_{D_{(0)}} \epsilon_{D_{(0)},t+1}$ \\ $0 < \theta_1 < 1,\; D_{(0),0} > \mu_D$\end{tabular} &
$P_{t+1} = \beta_0 + \beta_1 P_t + \beta_3 D_{(0),t+1}^2 + \sigma_P \epsilon_{P,t+1}$ &
Subsiding conflict with monthly camp turnover ($0 < \beta_1 < 1$) and quadratic arrival dependence. \\
\bottomrule
\end{tabular}%
}
\caption{Data-generating process (DGP) for four simulation scenarios. The parameter $\mu_D \equiv \theta_0 / (1 - \theta_1)$ denotes the stationary mean of the conflict AR(1) process when $0 < \theta_1 < 1$.}
\label{tab:dgp_specs}
\end{table}

\begin{table}
\centering
\resizebox{\textwidth}{!}{%
\begin{tabular}{l rrr rrr rrr}
\toprule
& \multicolumn{3}{c}{\textbf{Untreated (Median)}} & \multicolumn{3}{c}{\textbf{Ordered (Total)}} & \multicolumn{3}{c}{\textbf{Remaining (Median)}} \\
\cmidrule(lr){2-4} \cmidrule(lr){5-7} \cmidrule(lr){8-10}
\textbf{Scenario} & $\xi = 0.95$ & $\xi = 0.5$ & Prev.Avg. & $\xi = 0.95$ & $\xi = 0.5$ & Prev.Avg. & $\xi = 0.95$ & $\xi = 0.5$ & Prev.Avg. \\
\midrule
\begin{tabular}[c]{@{}l@{}}Quadratic population\\dependence on conflict\end{tabular} & 11,762 & 38,763 & 362,975 & 757,750 & 687,041 & 285,878 & 273,708 & 230,161 & 220,220 \\
\addlinespace[0.4em]
\begin{tabular}[c]{@{}l@{}}Linear population\\dependence on conflict\end{tabular} & 532 & 2,763 & 16,683 & 974,623 & 947,240 & 932,772 & 204,717 & 179,662 & 179,268 \\
\addlinespace[0.4em]
\begin{tabular}[c]{@{}l@{}}Linear population\\dependence with turnover\end{tabular} & 24,488 & 128,940 & 430,266 & 1,669,726 & 1,518,082 & 1,168,172 & 104,307 & 58,131 & 64,723 \\
\addlinespace[0.4em]
\begin{tabular}[c]{@{}l@{}}Quadratic population\\dependence with de-escalation\end{tabular} & 5,241 & 17,273 & 0 & 823,548 & 782,225 & 1,635,515 & 250,581 & 221,316 & 1,057,191 \\
\bottomrule
\end{tabular}%
}
\caption{Simulation results across four data-generating processes with 10,000 out-of-sample trajectories and 100 morbidities. Values report median total untreated cases at the end of the procurement period, total supply units ordered, and median total remaining units at the end of the procurement period. The $\xi = 0.95$ method has the lowest number of untreated cases for each of the DGPs, except the last DGP, when the UNHCR \textit{previous average} approach had 0 untreated cases after ordering 1.6 million units with roughly 1 million remaining units by the end of the procurement period.}
\label{tab:sim_results}
\end{table}

\section{Discussion}
\label{sec:discussion}
There are countless challenges in effectively funding, procuring, and providing humanitarian aid to those displaced from their homes. In this work, we focus on one very small aspect of the problem: how can one account for the forecasted dynamics of conflict, climate, and economic events, and how they drive displacement, to better optimize the amount of medical supplies needed in camps. We characterize a solution to this problem in the setting when camp data are collected at the population and monthly resolutions and modeled using parametric specifications for the corresponding conditional distributions.

Reflecting on this study, we offer three paths forward for increasing the effectiveness of humanitarian assistance in this setting.  The first is data collection in camps.  While models for various morbidities are advancing in the literature, there are few works on morbidity distributions in displaced populations \citep{reed2017forced}, let alone conditional distributions of morbidity rates given people's exposures to displacement drivers and exposure to unplanned migration. To address this issue, individual level data regarding people's exposures to displacement drivers and migration can be collected in conjunction with their morbidities during their time in camp. This data collection needs to be done in a safe way to protect the identity and health information of people in camp. Having individual-level data would enable estimation of morbidity conditional distributions given peoples' displacement histories. It would also enable researchers to build better models of displacement trajectories.

The second path forward is the better development of datasets and models for predicting conflict. Conflict is notoriously hard to predict and one of the leading drivers of displacement. As such, the accuracy of the present work depends largely on the accuracy of the conflict models used. Furthermore, better development of data sets and models of camp arrivals is needed for logistic operations to run with higher accuracy.  

The third path forward is extending our optimization framework to account for additional constraints common to many refugee camps. Delivery times are usually stochastic due to procurement hardships, and delivery routes can be affected by on-going regional conflicts. Storage space is also an unaddressed issue in the current work. Many medications require specific storage in terms of temperature control and exposure to light. Future work should also account for medication decay as a function of expected expiration dates at the time of delivery. There is a UNHCR protocol ``first expire first out'', for example, where prescribed medications are selected based on which are the first to expire. In order to incorporate this into our optimization framework, we would need data to break down inventories based on their expiration date distribution. There may also be daily/monthly limits to the camp's pharmacy's capacity for appointments. Finally, future work should account for procurement budget and variation in medical importance of different drugs.

Code for the simulation studies including the parameters of the data generating processes can be found at \hyperlink{https://github.com/daniel-s-cunha/FDM}{https://github.com/daniel-s-cunha/FDM}.

\newpage
\bibliography{Refs.bib}
\bibliographystyle{apalike}
\newpage
\section*{Appendix}
Proof for Proposition \ref{prop:identifiability}.

\begin{proof}
Let $H_t = (D_t, P_t, M_{t-1}, T_{t-1})$ be the conditioning variables for $M_t$ at time $t$, and let $L_t = (D_t,P_t,M_t,S_t,T_t)$ be all measurements at time $t$. The proof starts by identifying the potential joint CDF $F_{U^{(S_{t+\delta}+=\mathbf{\color{blue}{s}})}_{t+\delta+\tau}|L_t}(\mathbf{u})$, then identifies the potential marginal quantile vector. According to the graphical model assumed in Figure \ref{fig:DAG}, the conditioning variables $L_t$ block all backdoor paths from the intervention variable $S_{t+\delta}$ once all of the intermediate time points between $[t,t+\delta]$ and between $[t+\delta, t+\delta+\tau]$ are integrated out. Since the graphical assumption rules out unobserved confounding in those two intermediate windows, the potential joint CDF is thus identified through a longitudinal g-formula, but adjusted to account for a shift-intervention as follows,

\begin{align*}
&F_{U^{(S_{t+\delta}\pluseq\mathbf{\color{blue}{s}})}_{t+\delta+\tau} \mid L_t}(\mathbf{u}) 
= \int \dots \int F_{U_{t+\delta+\tau}\mid H_{t+\delta+\tau},S_{t+\delta+\tau}}(\mathbf{u}) \\
&\quad dF( S_{t+\delta+\tau} | S_{t+\delta+\tau-1}, T_{t+\delta+\tau-1} ) \\
&\quad dF( P_{t+\delta+\tau} | D_{t+\delta+\tau-1}, P_{t+\delta+\tau-1}, D_{t+\delta+\tau}) \\
&\quad dF( D_{t+\delta+\tau} | D_{t+\delta+\tau-1} ) \\
&\quad dF( T_{t+\delta+\tau-1} | M_{t+\delta+\tau-1},S_{t+\delta+\tau-1}) \\
&\quad dF( S_{t+\delta+\tau-1} | S_{t+\delta+\tau-2}, T_{t+\delta+\tau-2} ) \\
&\quad dF( M_{t+\delta+\tau-1} | M_{t+\delta+\tau-2}, T_{t+\delta+\tau-2},  D_{t+\delta+\tau-1}, P_{t+\delta+\tau-1} ) \\
&\quad \dots \\
&\quad dF( P_{t+\delta+2} | D_{t+\delta+1}, P_{t+\delta+1},D_{t+\delta+2} ) \\
&\quad dF( D_{t+\delta+2} | D_{t+\delta+1} ) \\
&\quad dF( T_{t+\delta+1} | M_{t+\delta+1}, S_{t+\delta+1}) \\
&\quad dF( S_{t+\delta+1} | S_{t+\delta}+\mathbf{\color{blue}{s}}, T_{t+\delta} ) \\
&\quad dF( M_{t+\delta+1} | M_{t+\delta}, T_{t+\delta}, D_{t+\delta+1}, P_{t+\delta+1} ) \\
&\quad dF( P_{t+\delta+1} | D_{t+\delta}, P_{t+\delta}, D_{t+\delta+1}) \\
&\quad dF( D_{t+\delta+1} | D_{t+\delta} ) \\
&\quad dF( T_{t+\delta} | M_{t+\delta} , S_{t+\delta}+\mathbf{\color{blue}{s}}) \\
&\quad dF( S_{t+\delta} | S_{t+\delta-1}, T_{t+\delta-1} )\\
&\quad dF( M_{t+\delta} | M_{t+\delta-1}, T_{t+\delta-1}, D_{t+\delta}, P_{t+\delta}) \\
&\quad \dots \\
&\quad dF( P_{t+2} | D_{t+1}, P_{t+1}, D_{t+2}) \\
&\quad dF( D_{t+2} | D_{t+1} )\\
&\quad dF( T_{t+1} | M_{t+1}, S_{t+1})\\
&\quad dF( S_{t+1} | S_t, T_t )\\
&\quad dF( M_{t+1} | M_t, T_t, D_{t+1}, P_{t+1}) \\
&\quad dF( P_{t+1} | D_t, P_t, D_{t+1}) \\
&\quad dF( D_{t+1} | D_t ).
\end{align*}
Thus, the potential joint CDF $F_{U^{(S_{t+\delta}\pluseq\mathbf{\color{blue}{s}})}_{t+\delta+\tau} \mid L_t}(\mathbf{u})$ is identified, and therefore the potential marginal CDFs $F_{U^{(S_{t+\delta}\pluseq\mathbf{\color{blue}{s}})}_{t+\delta+\tau,j} \mid L_t}(u)$ are also identified for each morbidity $1\le j\le n_0$. The $\xi$-quantile vector is defined for each $j$th component as,
\[
F_{U^{(S_{t+\delta}\pluseq\mathbf{\color{blue}{s}})}_{t+\delta+\tau,j} \mid L_t}^{-1}(\xi) \equiv \inf \left\{ u \ge 0 : F_{U^{(S_{t+\delta}\pluseq\mathbf{\color{blue}{s}})}_{t+\delta+\tau,j} \mid L_t}(u) \ge \xi \right\}\text{, for }1\le j \le n_0.
\]
Since each $F_{U^{(S_{t+\delta}\pluseq\mathbf{\color{blue}{s}})}_{t+\delta+\tau,j} \mid L_t}(u)$ is a marginal cumulative distribution function, the set over $u$ is bounded below and closed, since the CDF is right continuous. Thus, the infimum exists and is unique, for any target probability $\xi \in (0,1)$. As such, the $\xi$-quantile vector of the potential untreated conditional distribution is nonparametrically identified.
\end{proof}

\subsection*{Additional simulation study results}
\begin{figure}
    \includegraphics[width=1.\linewidth]{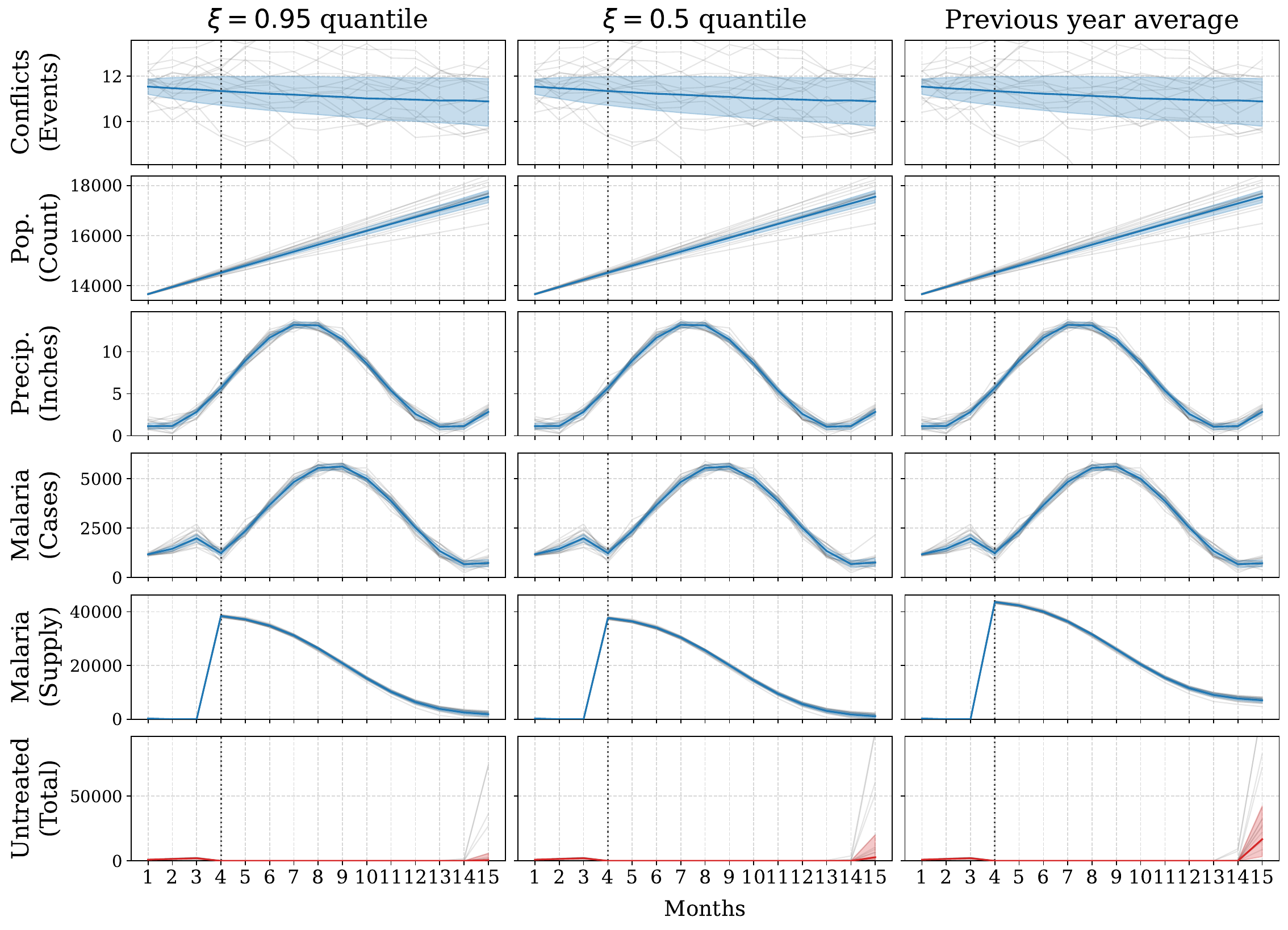}
    \caption{Ten thousand simulations from the second DGP with stationary conflict distribution and population distribution that depends linearly on the number of conflict events (see Table \ref{tab:dgp_specs}), under each optimized policy for 100 morbidities. The conflict distribution starts higher than its stationary point because the initial 12-month simulation used for training ended with that realized value, which is the starting point for the present simulations. (\textit{Left})  Policy optimization with quantile constraints $\xi = 0.95$. (\textit{Middle}) Same as Left but using quantile constraints $\xi = 0.5$. (\textit{Right}) Optimization according to the UNHCR guidelines. The vertical dotted line is the time of delivery. The number of malaria cases is shown for all three scenarios in row 4, and the corresponding malaria drug supply is in row 5 below it. The total number of untreated cases for all 100 morbidities is in the last row.
    }
    \label{fig:scenario2_dynamic}
\end{figure}

\begin{figure}
    \includegraphics[width=1.\linewidth]{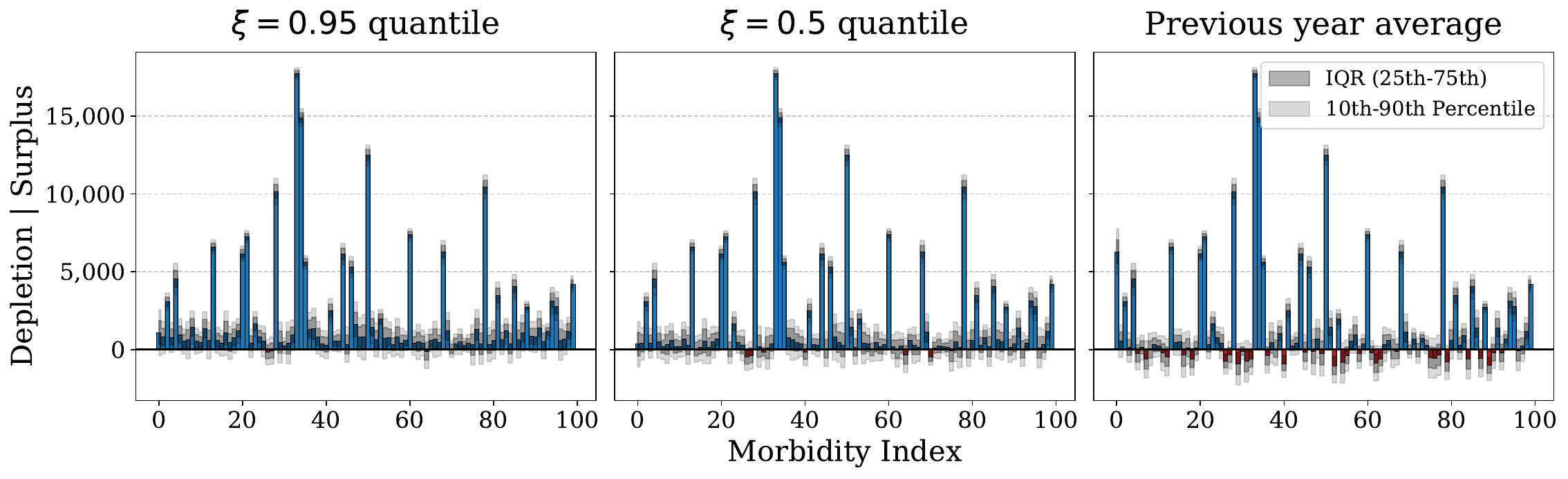}
    \caption{A corresponding figure from the second DGP (see Table \ref{tab:dgp_specs}) showing the surplus/depletion of medical supplies for each of the 100 morbidities by the end of the procurement period for the three methods under consideration.}
    \label{fig:scenario2_counts}
\end{figure}

\begin{figure}
    \includegraphics[width=1.\linewidth]{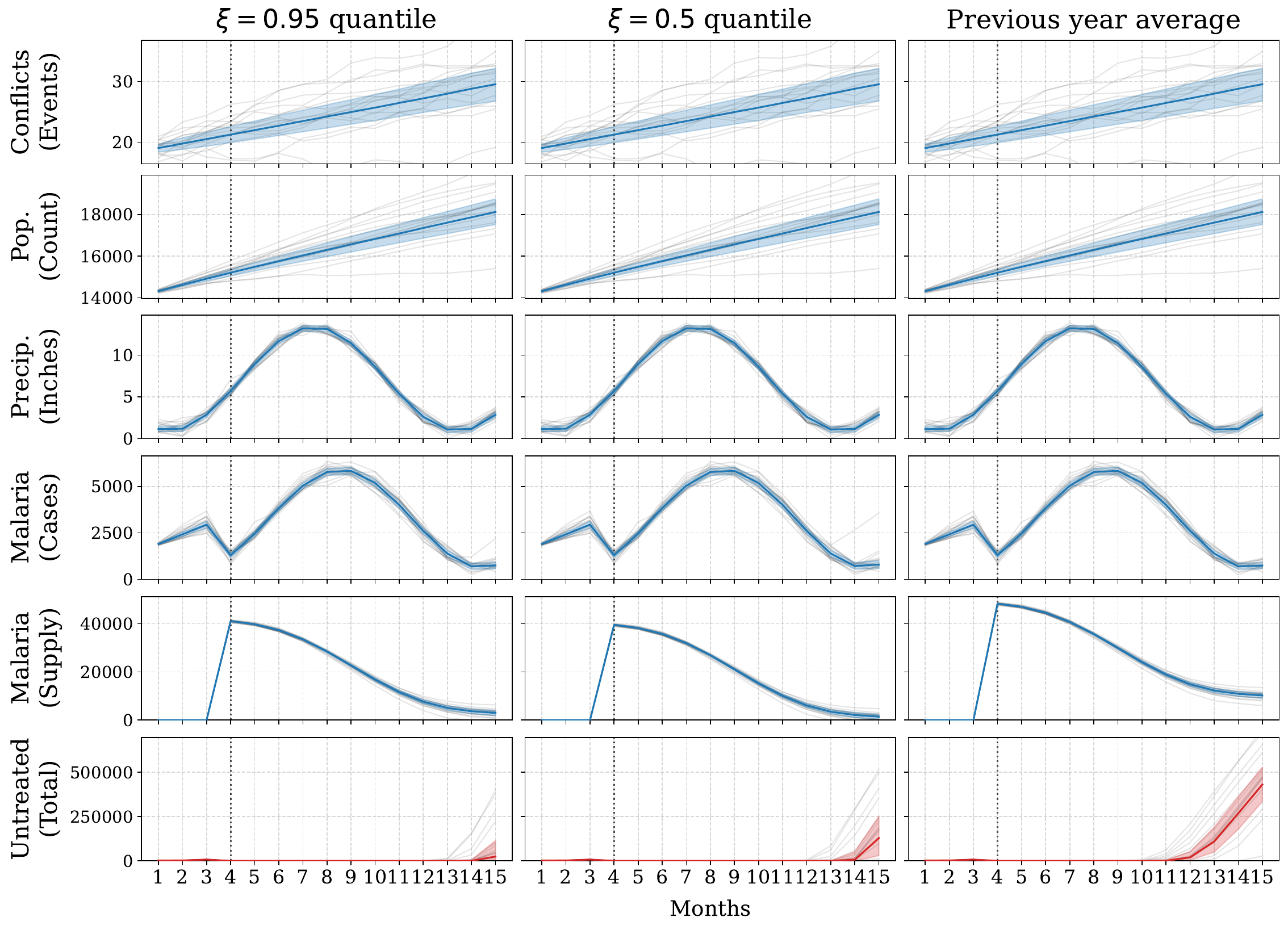}
    \caption{Ten thousand simulations from the third DGP with nonstationary conflict distribution and population distribution that depends linearly on the number of conflict events (see Table \ref{tab:dgp_specs}), under each optimized policy for 100 morbidities. (\textit{Left})  Policy optimization with quantile constraints $\xi = 0.95$. (\textit{Middle}) Same as Left but using quantile constraints $\xi = 0.5$. (\textit{Right}) Optimization according to the UNHCR guidelines. The vertical dotted line is the time of delivery. The number of malaria cases is shown for all three scenarios in row 4, and the corresponding malaria drug supply is in row 5 below it. The total number of untreated cases for all 100 morbidities is in the last row.
    }
    \label{fig:scenario3_dynamic}
\end{figure}

\begin{figure}
    \includegraphics[width=1.\linewidth]{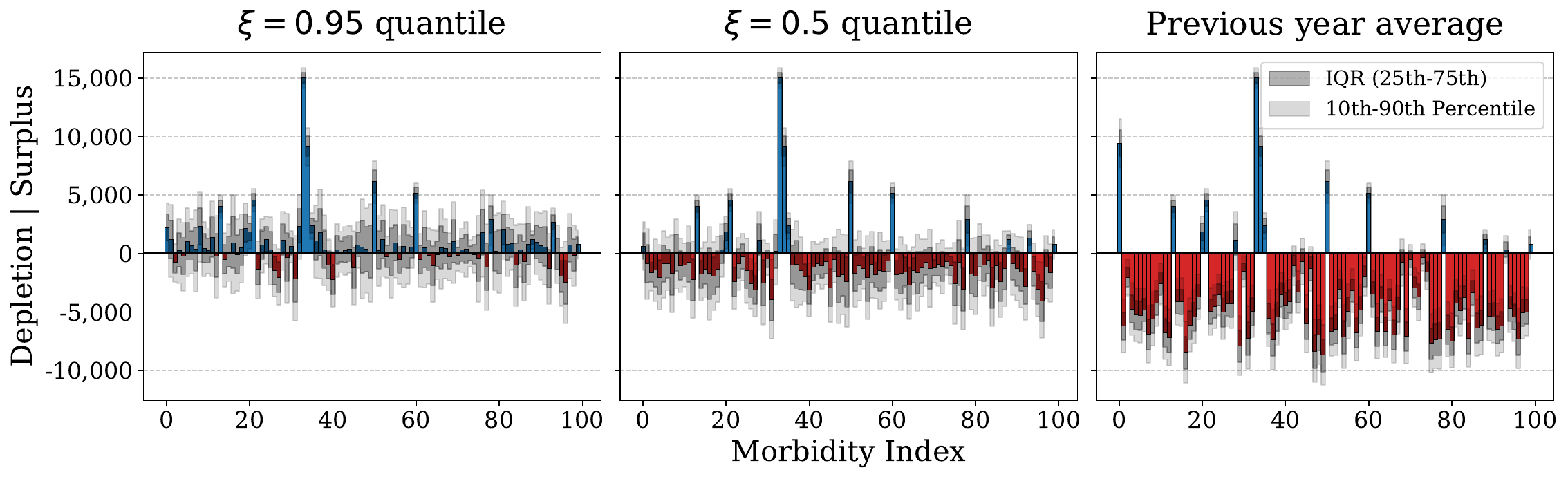}
    \caption{A corresponding figure from the third DGP (see Table \ref{tab:dgp_specs}) showing the surplus/depletion of medical supplies for each of the 100 morbidities by the end of the procurement period for the three methods under consideration.}
    \label{fig:scenario3_counts}
\end{figure}

\begin{figure}
    \includegraphics[width=1.\linewidth]{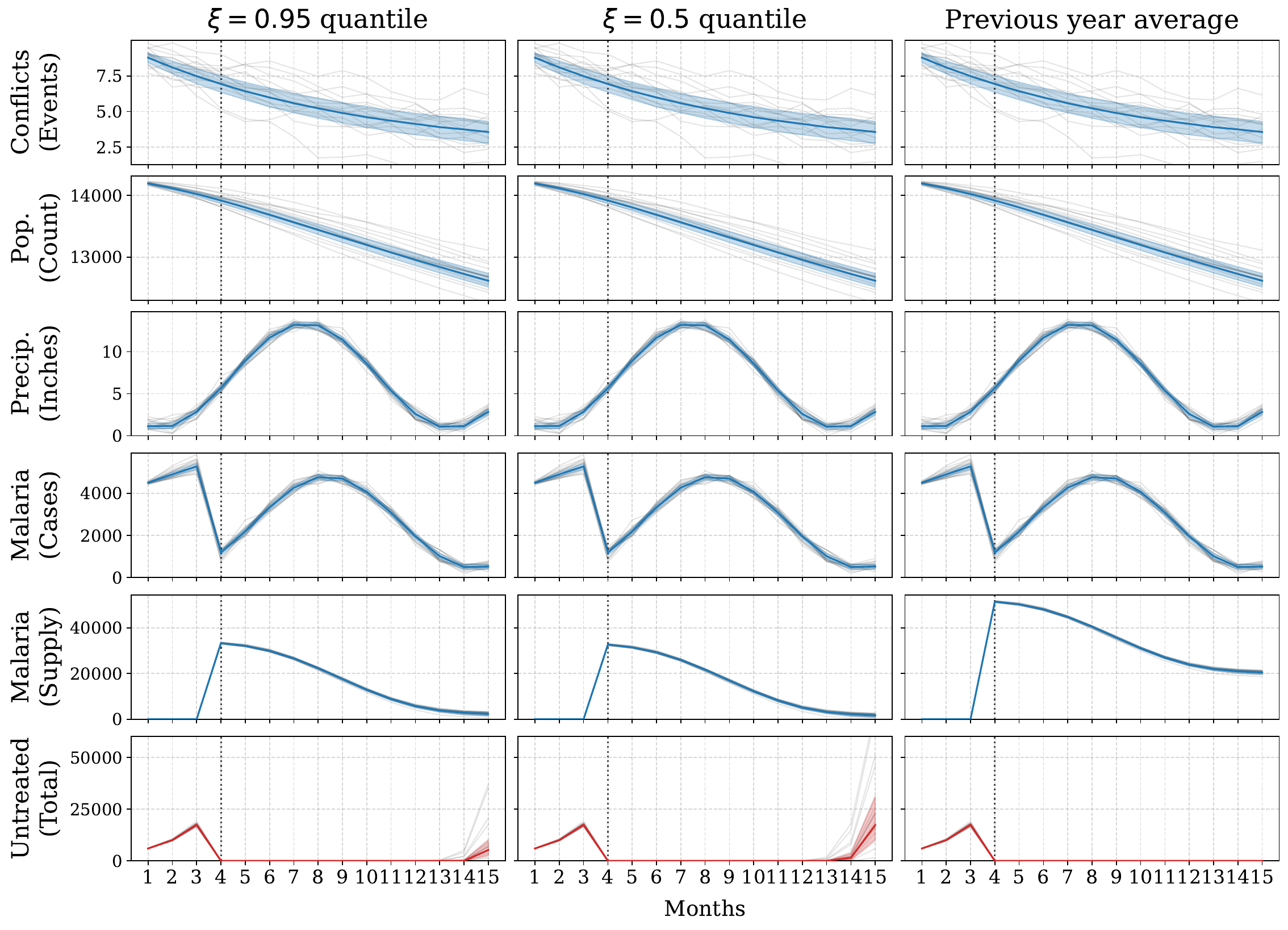}
    \caption{Ten thousand simulations from the fourth DGP with de-escalating conflict distribution and population distribution that depends quadratically on the number of conflict events (see Table \ref{tab:dgp_specs}), under each optimized policy for 100 morbidities. The UNHCR \textit{previous average} approach in this case over-orders supplies by roughly 1 million units, see Figure \ref{fig:scenario4_counts}. (\textit{Left})  Policy optimization with quantile constraints $\xi = 0.95$. (\textit{Middle}) Same as Left but using quantile constraints $\xi = 0.5$. (\textit{Right}) Optimization according to the UNHCR guidelines. The vertical dotted line is the time of delivery. The number of malaria cases is shown for all three scenarios in row 4, and the corresponding malaria drug supply is in row 5 below it. The total number of untreated cases for all 100 morbidities is in the last row.
    }
    \label{fig:scenario4_dynamic}
\end{figure}

\begin{figure}
    \includegraphics[width=1.\linewidth]{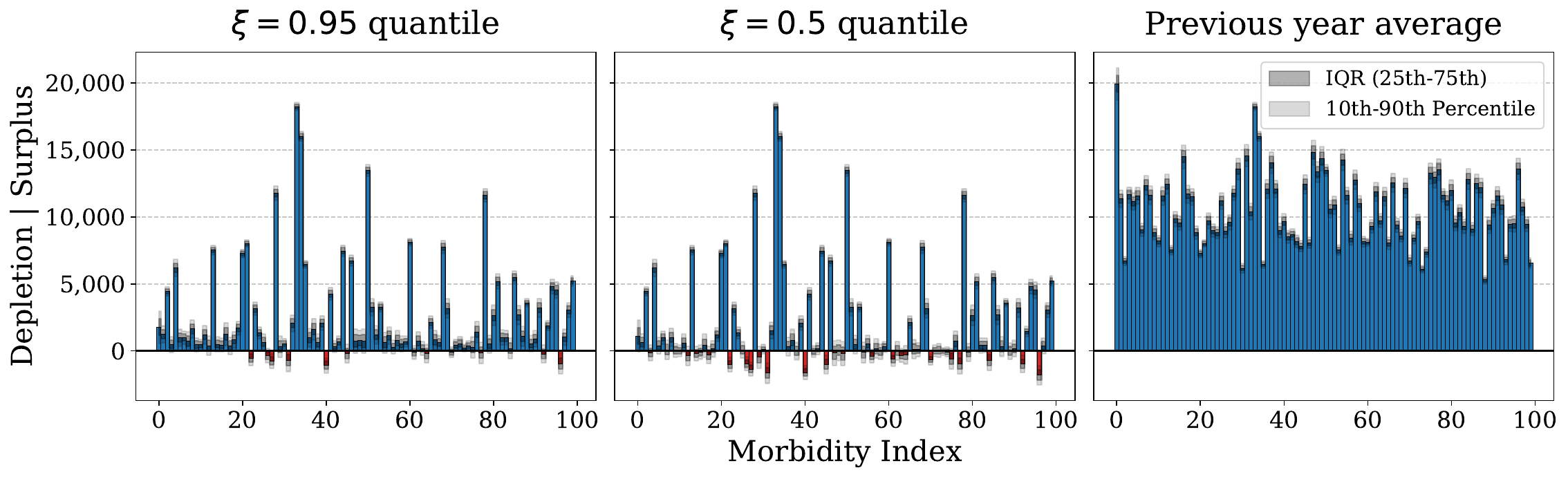}
    \caption{A corresponding figure from the fourth DGP (see Table \ref{tab:dgp_specs}) showing the surplus/depletion of medical supplies for each of the 100 morbidities by the end of the procurement period for the three methods under consideration.}
    \label{fig:scenario4_counts}
\end{figure}

This section provides results on the remaining scenarios of the data generating processes. DGP 2 in Figures \ref{fig:scenario2_dynamic} and \ref{fig:scenario2_counts} has a conflict distribution that begins at stationarity and a population distribution that depends linearly on the number of conflict events. DGP 3 in Figures \ref{fig:scenario3_dynamic} and \ref{fig:scenario3_counts} has a nonstationary increasing conflict distribution with a population distribution that depends linearly on the number of conflict events. DGP 4 in Figures \ref{fig:scenario4_dynamic} and \ref{fig:scenario4_counts} has a de-escalating conflict event distribution over time with a quadratic population dependence on the number of conflict events.  More details on the data generating processes are available in Table \ref{tab:dgp_specs}. 

\end{document}